\documentclass[%
 reprint,
 amsmath,amssymb,
 aps,
 pra,
 longbibliography,
 floatfix, % Allow REVTeX to resolve difficult float placements.
]{revtex4-2}

\usepackage{array}[=2016-10-06]
\usepackage{graphicx}% Include figure files
\usepackage{dcolumn}% Align table columns on decimal point
\usepackage{bm}% bold math
\usepackage{microtype}
\usepackage{float}
\usepackage{booktabs}
\usepackage{needspace}
\usepackage{placeins}% Keep the isotope-shift summaries within their subsections.
\usepackage{tabularx}
\usepackage{xcolor} % Review-only highlighting of proposed manuscript edits
\usepackage[hidelinks]{hyperref}% Clickable citations, equations, figures, and sections
\newif\ifshowreviewedits
\showrevieweditsfalse

\begin{document}

\preprint{APS/123-QED}

\title{Spectroscopy of low-lying triplet states in neutral zinc}% Force line breaks with \\

\author{Felix Waldherr}
 \email{fwaldher@uni-bonn.de}
\author{Lukas Möller}
\author{Simon Stellmer}%
\affiliation{%
 University of Bonn, Nussallee 12, 53115 Bonn, Germany
}%

\date{\today}% It is always \today, today,

\begin{abstract}
We present a comprehensive spectroscopic characterization of the ${}^{3}\mathrm{P}_{0,1,2}\rightarrow{}^{3}\mathrm{S}_1$ transitions in neutral zinc. Optical shelving and state-selective fluorescence detection enable isotope-resolved measurements of all five stable isotopes and hyperfine spectroscopy of $^{67}$Zn. The measured frequencies constrain the hyperfine structure of the $4s4p\,{}^{3}\mathrm{P}_J$ and $4s5s\,{}^{3}\mathrm{S}_1$ states and yield the energies of the metastable ${}^{3}\mathrm{P}_0$ and ${}^{3}\mathrm{P}_2$ states for each isotope. For $^{67}$Zn, we obtain reconstructed ${}^{1}\mathrm{S}_0\rightarrow{}^{3}\mathrm{P}_0$ and ${}^{1}\mathrm{S}_0\rightarrow{}^{3}\mathrm{P}_2$ transition frequencies of $968.6695968(83)$ and $986.0278485(83)\,\mathrm{THz}$, respectively. These results narrow the frequency search for direct spectroscopy of the metastable states, including the clock transition in zinc.

\end{abstract}
\maketitle

%\tableofcontents

\section{\label{sec:introduction}Introduction}

Optical atomic clocks provide exceptionally precise frequency references for timekeeping, relativistic geodesy, and tests of fundamental physics~\cite{Ludlow2015,Mehlstaubler2018}. Alkaline-earth and alkaline-earth-like atoms are established platforms for neutral-atom optical clocks~\cite{Sterr2004,Takamoto2005,Bloom2014,Lisdat2016,Aeppli2024,Hinkley2013}. Their electronic structure combines strong dipole-allowed transitions for cooling and detection, narrow intercombination lines for further laser cooling, and long-lived clock states suitable for precision spectroscopy.

Zinc shares this electronic structure and is predicted to exhibit a small blackbody-radiation shift of its ${}^{1}\mathrm{S}_{0}\rightarrow{}^{3}\mathrm{P}_{0}$ clock transition~\cite{DzubaDerevianko2019,Chamoli2024}, making it a promising candidate for timekeeping, particularly since blackbody-radiation shifts remain an important contribution to the uncertainty of strontium lattice clocks~\cite{Aeppli2024}. Nonetheless, zinc remains comparatively unexplored as a platform for optical clocks and quantum metrology. Recent advances include laser cooling on the broad ${}^{1}\mathrm{S}_{0}\rightarrow{}^{1}\mathrm{P}_{1}$ transition at $214\,\mathrm{nm}$~\cite{Moeller2025} and precision spectroscopy of both this transition~\cite{Roeser2024} and the narrow ${}^{1}\mathrm{S}_{0}\rightarrow{}^{3}\mathrm{P}_{1}$ intercombination line at $308\,\mathrm{nm}$~\cite{Waldherr2026}, enabled by the development of suitable ultraviolet laser sources for zinc and related atomic species~\cite{Bueki2021,Moeller2025,PadillaCastillo2025,Li2027UV}.

The next step toward realizing a zinc optical clock is the direct observation of the ultranarrow ${}^{1}\mathrm{S}_0\rightarrow{}^{3}\mathrm{P}_0$ transition. The available tabulated level energies imply a search interval of several hundred MHz~\cite{Gullberg2000} and do not provide the individual isotope-resolved clock frequencies. To substantially narrow the search for each isotope, the strong electric-dipole transitions connecting the ${}^{3}\mathrm{P}_J$ manifold through the common ${}^{3}\mathrm{S}_1$ state can be exploited. Combining their measured frequencies with those of the intercombination line allows the metastable-state energies to be reconstructed without directly exciting the forbidden transitions.

Here, we investigate the triplet-state manifold in a thermal beam of neutral zinc. Sequential excitation on the ${}^{1}\mathrm{S}_0\rightarrow{}^{3}\mathrm{P}_1$ and ${}^{3}\mathrm{P}_1\rightarrow{}^{3}\mathrm{S}_1$ transitions populates the metastable ${}^{3}\mathrm{P}_0$ and ${}^{3}\mathrm{P}_2$ states through spontaneous decay from ${}^{3}\mathrm{S}_1$. The populations are subsequently probed via the ${}^{3}\mathrm{P}_0\rightarrow{}^{3}\mathrm{S}_1$ and ${}^{3}\mathrm{P}_2\rightarrow{}^{3}\mathrm{S}_1$ transitions, respectively, using state-selective fluorescence detection. From isotope-resolved spectroscopy of all three ${}^{3}\mathrm{P}_J\rightarrow{}^{3}\mathrm{S}_1$ transitions, we reconstruct the ground-state transition frequencies to both metastable states for all five stable isotopes, with absolute standard uncertainties of approximately $8\,\mathrm{MHz}$. This provides isotope-specific starting points for future direct spectroscopy. To our knowledge, these are the first isotope-resolved determinations of the ground-state transition frequencies to both metastable states.

\section{\label{sec:experimental_setup}Experimental setup}
\begin{figure*}[!t]
\centering
% SIMON: check the highlighted 307.6 nm label in the original artwork (no explicit instruction attached).
\includegraphics[width=\linewidth]{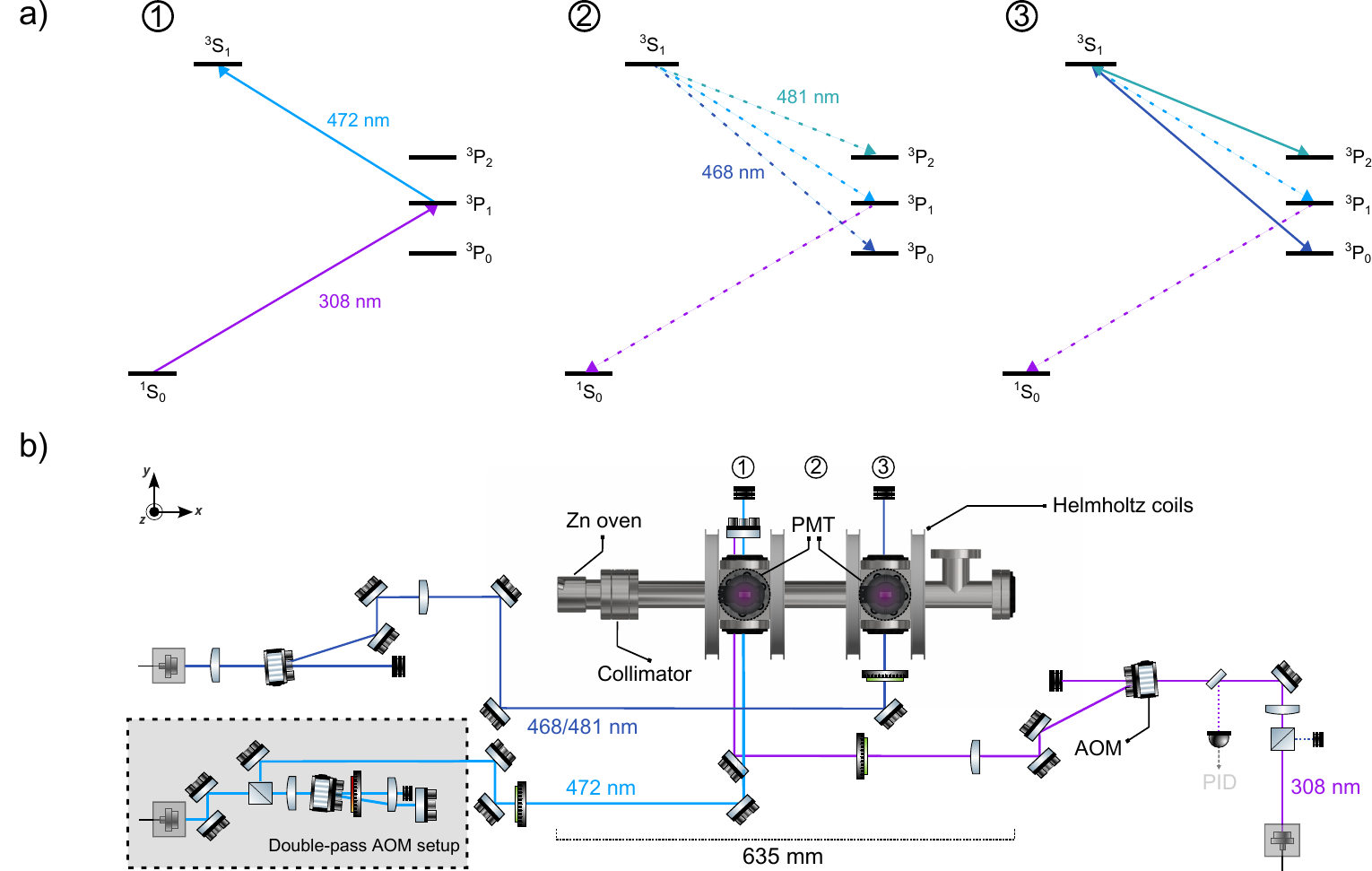}
% CAPTION REVISED: identify the 468-nm-only readout pathway shown in panel (a).
\caption{Shelving and fluorescence readout in neutral zinc.
(a) Sequential excitation at $308$ and $472\,\mathrm{nm}$ \textcircled{1}, spontaneous decay from ${}^{3}\mathrm{S}_1$ into the ${}^{3}\mathrm{P}_J$ manifold and from ${}^{3}\mathrm{P}_1$ to the ground state \textcircled{2}, and the $468\,\mathrm{nm}$ or $481\,\mathrm{nm}$ readout \textcircled{3}. Solid and dashed arrows denote excitation and radiative decay, respectively. (b) Atomic-beam apparatus with spatially separated excitation and readout, fluorescence collection, and field coils. The optical path shown for the readout corresponds to $468\,\mathrm{nm}$; $481\,\mathrm{nm}$ uses the analogous path. Inset: double-pass acousto-optic modulator (AOM) arrangement for the $472\,\mathrm{nm}$ beam.}

\label{fig:shelving_setup}
\end{figure*}

Figure~\ref{fig:shelving_setup} shows the shelving scheme and apparatus,
which builds on the thermal-beam source and $308\,\mathrm{nm}$ laser system of Ref.~\cite{Waldherr2026}. Related spectroscopic schemes in atomic beams have been employed previously~\cite{Beyer2017,Courtillot2005}.

A resistively heated oven operated at approximately $400\,{}^\circ\mathrm{C}$ generates a collimated beam of neutral zinc atoms propagating along the $\mathrm{x}$ axis. The spectroscopy beams intersect the atomic beam transversely, while fluorescence is collected along the $\mathrm{z}$ axis. Two consecutive CF40 vacuum cubes define spatially separated preparation and readout regions, each equipped with an independent pair of Helmholtz coils for magnetic-field control. Fluorescence is collected by photomultiplier tubes (Hamamatsu H9306-05) PMT1 and PMT2 in the first and second cubes, respectively. The spatial separation suppresses scattered preparation light in the readout region.

\subsection{\label{subsec:shelving_scheme}Shelving and readout scheme}

The spectroscopic scheme illustrated in Fig.~\ref{fig:shelving_setup}(a) exploits the $4s4p\,{}^{3}\mathrm{P}_J$ levels and the radiative decay channels of the $4s5s\,{}^{3}\mathrm{S}_1$ state~\cite{Gullberg2000,Kerkhoff1980}. Population transfer into the triplet manifold is achieved through sequential excitation on the ${}^{1}\mathrm{S}_0\rightarrow{}^{3}\mathrm{P}_1$ transition at $308\,\mathrm{nm}$ and the ${}^{3}\mathrm{P}_1\rightarrow{}^{3}\mathrm{S}_1$ transition at $472\,\mathrm{nm}$. The ultraviolet light is generated by the frequency-quadrupled diode-laser system described in Ref.~\cite{Waldherr2026} and stabilized to an ultralow-expansion (ULE) cavity using the Pound--Drever--Hall technique. The $472\,\mathrm{nm}$ light is provided by a TOPTICA DL pro HP diode laser, delivering approximately $1.6\,\mathrm{mW}$ in a beam of $5\,\mathrm{mm}$ diameter.

The two beams are displaced by approximately $10\,\mathrm{mm}$ along the atomic-beam direction (region \textcircled{1} in Fig.~\ref{fig:shelving_setup}). At a mean longitudinal atomic velocity of approximately $466\,\mathrm{m/s}$~\cite{Waldherr2026}, the ${}^{3}\mathrm{P}_1$ lifetime of about $26\,\mu\mathrm{s}$ corresponds to a $1/e$ flight distance of $12\,\mathrm{mm}$, allowing a fraction of atoms excited by the UV light to reach the shelving beam before spontaneous decay. PMT1 detects either the depletion of the $308\,\mathrm{nm}$ fluorescence upon shelving or the $481\,\mathrm{nm}$ fluorescence emitted by ${}^{3}\mathrm{S}_1$, depending on the selected detection wavelength. 
The ${}^{3}\mathrm{S}_1$ lifetime of $8.0(4)\,\mathrm{ns}$~\cite{Kerkhoff1980} corresponds to a flight distance of approximately $4\,\mu\mathrm{m}$. Spontaneous decay distributes the population among the ${}^{3}\mathrm{P}_J$ states with unequal branching ratios, the largest being that into ${}^{3}\mathrm{P}_2$~\cite{Kerkhoff1980}. During transit (region \textcircled{2}), the remaining ${}^{3}\mathrm{P}_1$ population decays to the ground state, whereas atoms in the metastable ${}^{3}\mathrm{P}_0$ and ${}^{3}\mathrm{P}_2$ states survive to the readout region.

% SIMON TODO: insert the measured distance from the shelving beam to the readout beam in mm.
In the downstream readout region (region \textcircled{3}), the metastable populations are selectively probed through the ${}^{3}\mathrm{P}_0\rightarrow{}^{3}\mathrm{S}_1$ and ${}^{3}\mathrm{P}_2\rightarrow{}^{3}\mathrm{S}_1$ transitions near $468$ and $481\,\mathrm{nm}$, respectively. Both wavelengths are generated by independent TOPTICA DL pro diode lasers, each delivering approximately $0.7\,\mathrm{mW}$ at the atoms with a beam diameter of $1.5\,\mathrm{mm}$. In either case, excitation to ${}^{3}\mathrm{S}_1$ is followed by spontaneous emission on all three triplet decay channels. To distinguish fluorescence from scattered readout light, we detect photons at a wavelength different from the excitation wavelength: $481\,\mathrm{nm}$ (${}^{3}\mathrm{S}_1\rightarrow{}^{3}\mathrm{P}_2$) for the $468\,\mathrm{nm}$ excitation and $472\,\mathrm{nm}$ (${}^{3}\mathrm{S}_1\rightarrow{}^{3}\mathrm{P}_1$) for the $481\,\mathrm{nm}$ excitation. The corresponding bandpass filter selects the detection channel of PMT2.
% AUTHOR: replace Fig. 1 with your final schematic; the existing figure is retained as a placeholder.

\subsection{\label{subsec:shelving_theory}Laser modulation and stabilization}

To enhance detection sensitivity and enable active stabilization of the shelving laser, the laser beams are independently modulated. The $308\,\mathrm{nm}$ light is shifted by a $+200\,\mathrm{MHz}$ acousto-optic modulator (AOM) and amplitude-modulated at $f_m(308)=10\,\mathrm{kHz}$, imprinting the modulation on the subsequent shelving signal~\cite{Waldherr2026}.

To maintain resonant excitation of the ${}^{3}\mathrm{P}_1\rightarrow{}^{3}\mathrm{S}_1$ transition, the $472\,\mathrm{nm}$ laser is frequency-stabilized using frequency-modulation spectroscopy. The light passes through an AOM in double-pass configuration operated at a center frequency of $f_{472}=200\,\mathrm{MHz}$. Sinusoidal frequency modulation at $f_m(472)=2.6\,\mathrm{kHz}$ with a peak frequency excursion of $10\,\mathrm{MHz}$ per pass yields a total frequency shift of $400\,\mathrm{MHz}$ and a peak excursion of $20\,\mathrm{MHz}$ at the atoms. Demodulation of the fluorescence signal using a lock-in amplifier (Liquid Instruments, Moku:Go) provides a dispersive error signal used to lock the laser to the atomic resonance.

For state-selective readout, both the $468\,\mathrm{nm}$ and $481\,\mathrm{nm}$ beams are frequency-shifted by $200\,\mathrm{MHz}$ using single-pass AOMs and amplitude-modulated at $f_m=6\,\mathrm{kHz}$. Lock-in demodulation of the fluorescence at $f_m$ isolates the readout signal from unmodulated background and fluorescence generated by the preparation beams.

\subsection{\label{subsec:frequency_reference}Frequency referencing}

A HighFinesse WS8-10 wavelength meter (WLM) monitors the UV laser frequency at the second harmonic of the infrared fundamental, near $616\,\mathrm{nm}$, as well as those of the $468$, $472$, and $481\,\mathrm{nm}$ lasers. The WLM is calibrated against the Ca intercombination line at $657\,\mathrm{nm}$; its calibration is monitored using the infrared fundamental associated with the Hg intercombination reference at $254\,\mathrm{nm}$. The transition frequencies reported here include the corresponding frequency-conversion and AOM shifts.

The absolute frequency uncertainty is dominated by the WLM accuracy, specified by the manufacturer as $10\,\mathrm{MHz}$ ($3\sigma$) in the visible spectral range. This specification yields a standard uncertainty of $3.3\,\mathrm{MHz}$ for each of the directly measured blue transition frequencies. For the $308\,\mathrm{nm}$ transition, frequency doubling of the WLM-monitored $616\,\mathrm{nm}$ light increases this contribution to $6.7\,\mathrm{MHz}$. Assuming independent uncertainties, their quadrature sum gives an WLM-only uncertainty of approximately $8.2\,\mathrm{MHz}$ for the reconstructed metastable-state transition frequencies. Additional contributions are discussed in Sec.~\ref{subsubsec:frequency_uncertainties}.

To characterize the WLM linearity relevant to isotope-shift measurements, we use the measured free spectral range of the ULE cavity, $\nu_{\mathrm{FSR}}=1497.080(80)\,\mathrm{MHz}$ at the infrared fundamental of the $308\,\mathrm{nm}$ laser system, as a frequency reference. Successive longitudinal modes and known radio-frequency offsets provide reference intervals, scaled by a factor of two at the monitored second harmonic near $616\,\mathrm{nm}$. The standard deviation of the residuals from a linear fit is $0.434\,\mathrm{MHz}$, corresponding to $0.61\,\mathrm{MHz}$ for the difference of two independent readings. To allow for possible wavelength dependence of the WLM linearity beyond the range characterized near $616\,\mathrm{nm}$, we assign a conservative $1\,\mathrm{MHz}$ standard uncertainty to the measured isotope shifts.
% SIMON 43: quantization of WLM readout not established; check raw readings before interpreting residuals.

\section{\label{sec:results}Results}
\begin{figure}[!tb]
\centering
\includegraphics[width=\linewidth]{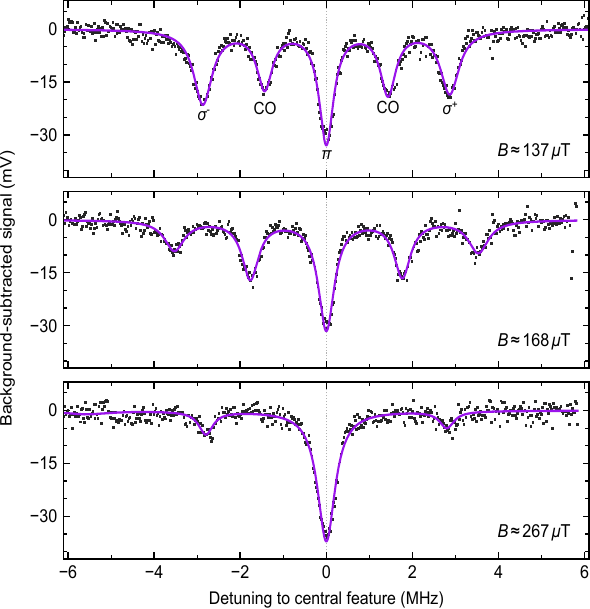}
% AUTHOR: update Fig. 2 as indicated in your annotations.
% CAPTION REVISED: panel features and numerical fields verified in the figure.
\caption{Background-subtracted Doppler-free ${}^{64}\mathrm{Zn}$ spectra on the
${}^{1}\mathrm{S}_0\rightarrow{}^{3}\mathrm{P}_1$ transition at $308\,\mathrm{nm}$, recorded at several magnetic-field strengths (top to bottom). The outer $\sigma^{\pm}$ features and crossover resonances
(CO) become progressively weaker relative to the central $\pi$ component.}
\label{fig:308_reference}
\end{figure}

The narrow ${}^{1}\mathrm{S}_0\rightarrow{}^{3}\mathrm{P}_1$ transition at $308\,\mathrm{nm}$ provides the starting point for spectroscopy of the zinc triplet manifold, serving as a reference for state preparation, beam alignment, and magnetic-field characterization. In both interaction regions, the narrow Doppler-free resonances superimposed on the Doppler-broadened fluorescence profiles are used to optimize the laser alignment relative to the atomic beam and to determine the local magnetic field from the Zeeman splitting. Representative spectra of ${}^{64}$Zn recorded at different magnetic field strengths are shown in Figure~\ref{fig:308_reference}.
As illustrated in Fig. \ref{fig:shelving_setup}(b), the magnetic field is applied along the $\mathrm{x}$ axis, defining the quantization axis and lifting the degeneracy of the $m_J=0,\pm1$ sublevels. During the measurements, both coil pairs are operated at 500 mA, producing a magnetic field of approximately $160\ \mu\mathrm{T}$ with a calibration uncertainty of $1 \ \mu\mathrm{T}$. The laser polarizations are monitored using a polarization analyzer (Schäfter+Kirchhoff SK010PA). % VERIFY: add manufacturer and model if available. % Field variation is not an absolute calibration uncertainty; verify separately.

\subsection{\label{subsec:472trans}Spectroscopy of the ${}^{3}\mathrm{P}_{1}\rightarrow{}^{3}\mathrm{S}_{1}$ transition}

\begin{figure}[b]
\centering
% CAPTION/FIGURE MATCH: use the supplied version that actually has the WLM inset.
\includegraphics[width=\linewidth]{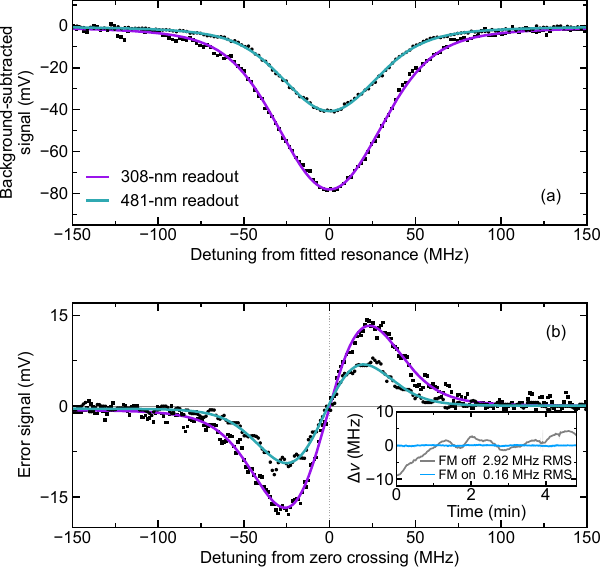}
% AUTHOR: update/add requested panel elements in Fig. 3.
\caption{Detection and locking of the $^{64}\mathrm{Zn}$
${}^{3}\mathrm{P}_{1}\rightarrow{}^{3}\mathrm{S}_{1}$ transition near $472\,\mathrm{nm}$.
(a) Depletion of the $308\,\mathrm{nm}$ fluorescence (purple) and fluorescence on the ${}^{3}\mathrm{S}_1\rightarrow{}^{3}\mathrm{P}_2$ decay channel at $481\,\mathrm{nm}$ (teal), with the latter inverted for comparison.
(b) Demodulated locking signals. Black points are measurements, and
purple and teal curves show fits to the respective channels. % AUTHOR: insert the actual fit function used for the demodulated error signals in panel (b), not the absorption profile in panel (a).
Inset: WLM frequency records with FM on (blue) and off (gray),
each relative to its own mean.}
\label{fig:472_detection_error_signal}
\end{figure}

The ${}^{3}\mathrm{P}_{1}\rightarrow{}^{3}\mathrm{S}_{1}$ transition at $472\,\mathrm{nm}$ enables population transfer from the optically prepared ${}^{3}\mathrm{P}_1$ state into the other triplet states via spontaneous decay. The shelving resonance can be detected through depletion of the $308\,\mathrm{nm}$ fluorescence or through ${}^{3}\mathrm{S}_1$ decay fluorescence at $468$, $472$, and $481\,\mathrm{nm}$, with the $481\,\mathrm{nm}$ channel offering the largest branching ratio among the blue decay channels and spectral separation from the $472\,\mathrm{nm}$ excitation. Figure~\ref{fig:472_detection_error_signal}(a) compares the $308$- and $481$-nm detection channels for ${}^{64}$Zn, shown as dips for ease of comparison. The larger depletion signal and the ability to retain the fluorescence detection scheme used for state preparation motivate our choice of the $308\,\mathrm{nm}$ channel for the subsequent spectroscopic measurements of this transition.

To enable spectroscopy of the metastable populations, the $472\,\mathrm{nm}$ shelving laser must remain resonant throughout the readout sequence. Figure~\ref{fig:472_detection_error_signal}(b) shows the dispersive error signals obtained by the method described in Sec.~\ref{subsec:shelving_theory}. Feedback to the laser piezo stabilizes the shelving frequency; for weaker isotope signals, the fitted line center instead defines a WLM-feedback setpoint. The inset compares WLM frequency records with and without FM locking, with RMS frequency excursions of $2.92\,\mathrm{MHz}$ and $0.16\,\mathrm{MHz}$ without and with FM locking, respectively. % AUTHOR: add quantitative frequency stability from the original time series if desired.

\begin{figure}[!tb]
\centering
\includegraphics[width=\linewidth]{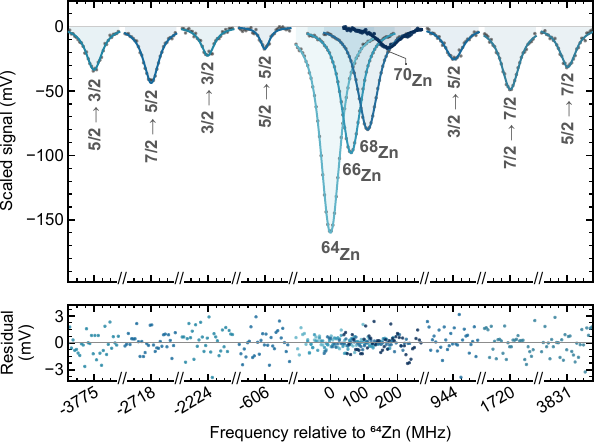}
% CAPTION REVISED: this PDF contains the 472-nm spectrum and fit residuals, not 472/468 panels.
\caption{Isotope-resolved spectra of the ${}^{3}\mathrm{P}_1\rightarrow{}^{3}\mathrm{S}_1$
transition near $472\,\mathrm{nm}$. Resonances of the bosonic isotopes and
resolved $^{67}\mathrm{Zn}$ hyperfine components ($F\rightarrow F'$) are shown
against frequency relative to $^{64}\mathrm{Zn}$; breaks in the frequency axis
separate spectral regions. Colored curves represent fitted line shapes, and the lower panel shows the corresponding residuals. For visibility, the $^{67}$Zn and $^{70}$Zn signals are scaled by a factor of six.}
\label{fig:472_identified_transitions}
\end{figure}

Spectra of the ${}^{3}\mathrm{P}_1\rightarrow{}^{3}\mathrm{S}_1$ transition were recorded for all five stable zinc isotopes. The corresponding isotope-resolved resonances are shown in Figure~\ref{fig:472_identified_transitions}.

Resonance frequencies were obtained using the fluorescence line-shape model of Ref.~\cite{Waldherr2026}, which accounts for the angular distribution of the collected light and the atomic velocity distribution. Increasing- and decreasing-frequency scans were fitted independently, and their resonance centers averaged with equal weight to reduce scan-direction-dependent effects. For all isotopes except $^{67}$Zn and $^{70}$Zn, for which the signal-to-noise ratio was insufficient for reliable frequency-modulation locking, the fitted resonance centers were cross-checked against the locking frequencies and found to agree within experimental uncertainties.

\subsubsection{\label{subsubsec:472_bosons}Bosonic isotopes}

The bosonic isotopes $^{64,66,68,70}$Zn have zero nuclear spin ($I=0$) and consequently exhibit no hyperfine structure. The $\pi$-polarized $308\,\mathrm{nm}$ light prepares atoms in the $m_J=0$ sublevel of ${}^{3}\mathrm{P}_1$. Due to its perpendicular polarization, the $472\,\mathrm{nm}$ laser couples this state equally to the two Zeeman-shifted ${}^{3}\mathrm{S}_1$ sublevels $m_J = \pm 1$, while excitation to the central sublevel is forbidden by the selection rules. At the magnetic field used in the measurements, the Zeeman splitting is not resolved. The symmetric excitation leaves the midpoint of the resonance unaffected by first-order Zeeman shifts.

Throughout, isotope shifts are defined relative to the most abundant isotope, $^{64}$Zn, as
\begin{equation}
\delta\nu_{\lambda,A}=\nu_{\lambda,A}-\nu_{\lambda,64}.
\label{eq:isotope_difference}
\end{equation} The isotope shifts and standard uncertainties, including the
$1\,\mathrm{MHz}$ WLM linearity contribution specified in
Sec.~\ref{subsec:frequency_reference}, are given in
Table~\ref{tab:isotope_shifts_472}. 

% ISOTOPE-SHIFT TABLE: identical layout across 468, 472, and 481 nm.

\begin{table}[h]
\caption{Isotope shifts of ${}^{3}\mathrm{P}_1\rightarrow{}^{3}\mathrm{S}_1$
at $472\,\mathrm{nm}$ relative to $^{64}$Zn, compared with
the results of Hately and Littlefield~\cite{Hately1958}.
All values are given in MHz. Parentheses denote uncertainties.
$^{\dagger}$ denotes the $^{67}$Zn hyperfine centroid.}
\label{tab:isotope_shifts_472}
\begin{ruledtabular}
\begin{tabular}{cD{.}{.}{3.5}c}
Isotope & \multicolumn{1}{c}{This work} & \multicolumn{1}{c}{Ref.~\cite{Hately1958}} \\
\hline
$^{66}$Zn            & 60.5(10) & 63(21) \\
$^{67}$Zn\rlap{$^{\dagger}$} & 69.5(11) & \multicolumn{1}{c}{---} \\
$^{68}$Zn            & 110.6(10) & 120(30) \\
$^{70}$Zn            & 172.7(14) & \multicolumn{1}{c}{---} \\
\end{tabular}
\end{ruledtabular}
\end{table}

The measured isotope shifts agree with the interferometric
results of Hately and Littlefield from 1958~\cite{Hately1958},
which, to our knowledge, constitute the only previous
measurements of this transition.

\subsubsection{\label{subsubsec:472_fermions}Hyperfine spectroscopy of $^{67}\mathrm{Zn}$}

For $^{67}$Zn, the nuclear spin $I=5/2$ gives rise to three hyperfine levels in the ${}^{3}\mathrm{P}_1$ and ${}^{3}\mathrm{S}_1$ states. By selectively preparing the individual ${}^{3}\mathrm{P}_1$ hyperfine levels with the $308\,\mathrm{nm}$ laser, we resolve all seven allowed transitions to ${}^{3}\mathrm{S}_1$, as shown in Figure~\ref{fig:472_identified_transitions}.

The measured $472\,\mathrm{nm}$ hyperfine components are related to the centroid frequency $\bar\nu_{472,67}$ by
\begin{equation}
\nu_{472,F\rightarrow F'}=\bar\nu_{472,67}
+\epsilon({}^{3}\mathrm{S}_1,F')-\epsilon({}^{3}\mathrm{P}_1,F),
\label{eq:fermionic_hyperfine_model}
\end{equation}
where $\epsilon({}^{2S+1}L_J,F)$ is the hyperfine shift from the state centroid, with $\sum_F(2F+1)\epsilon({}^{2S+1}L_J,F)=0$. Using the known ${}^{3}\mathrm{P}_1$ shifts~\cite{Waldherr2026}, we correct each branch by adding $\epsilon({}^{3}\mathrm{P}_1,F)$. For each upper level $F'$, $\tilde\nu_{472,F'}$ denotes the mean of the corrected frequencies reaching that level. The centroid follows from the degeneracy-weighted sum,
\begin{equation}
\bar\nu_{472,67}=\tfrac{1}{18}(4\tilde\nu_{472,3/2}+6\tilde\nu_{472,5/2}+8\tilde\nu_{472,7/2}).
\label{eq:hyperfine_centroid}
\end{equation}
The measured hyperfine components and the centroid obtained using the joint fit of Sec.~\ref{subsec:upper_hfs} are listed in Table~\ref{tab:472_hyperfine_frequencies}.

% TABLE STYLE: standardized REVTeX ruledtabular format, as in the PRA paper.
\begin{table}[h]
\caption{Measured $^{67}$Zn hyperfine transition frequencies of
${}^{3}\mathrm{P}_1\rightarrow{}^{3}\mathrm{S}_1$ near $472\,\mathrm{nm}$. Parentheses denote
standard uncertainties, dominated by the absolute WLM contribution.}
\label{tab:472_hyperfine_frequencies}
\begin{ruledtabular}
\begin{tabular}{cD{.}{.}{3.11}}
$F\rightarrow F'$ & \multicolumn{1}{c}{Frequency (THz)} \\
\hline
$3/2\rightarrow 3/2$ & 634.6836375(35) \\
$3/2\rightarrow 5/2$ & 634.6868093(35) \\
$5/2\rightarrow 3/2$ & 634.6820877(35) \\
$5/2\rightarrow 5/2$ & 634.6852559(36) \\
$5/2\rightarrow 7/2$ & 634.6896951(35) \\
$7/2\rightarrow 5/2$ & 634.6831454(35) \\
$7/2\rightarrow 7/2$ & 634.6875827(35) \\
\hline
Hyperfine centroid & 634.6859313(34) \\
\end{tabular}
\end{ruledtabular}
\end{table}

% FLOAT GROUP: finish the preceding spectroscopy topic before starting the next.
% float barrier removed to permit compact journal layout
\subsection{\label{subsec:468trans}Spectroscopy of the
${}^{3}\mathrm{P}_{0}\rightarrow{}^{3}\mathrm{S}_{1}$ transition}

With the $472\,\mathrm{nm}$ shelving laser stabilized to the isotope of interest, the population accumulated in the metastable ${}^{3}\mathrm{P}_0$ state is probed via the ${}^{3}\mathrm{P}_0\rightarrow{}^{3}\mathrm{S}_1$ transition at $468\,\mathrm{nm}$ in the second interaction region. The resulting fluorescence is detected at $481\,\mathrm{nm}$, corresponding to the strong ${}^{3}\mathrm{S}_1\rightarrow{}^{3}\mathrm{P}_2$ decay channel~\cite{Kerkhoff1980}. This provides a state-selective readout with spectral separation between excitation and detection.

\begin{figure}[!tb]
\centering
\includegraphics[width=\linewidth]{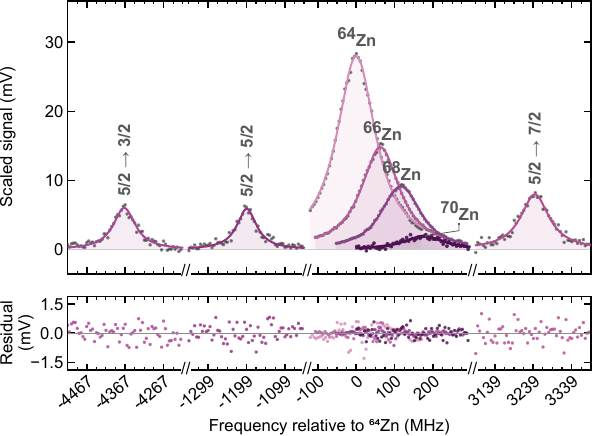}
% CAPTION REVISED: the attached 468-nm PDF contains one spectrum and residuals.
\caption{Isotope-resolved spectra of the ${}^{3}\mathrm{P}_0\rightarrow{}^{3}\mathrm{S}_1$
transition near $468\,\mathrm{nm}$, including the resolved components of
$^{67}\mathrm{Zn}$. The frequency is referenced to $^{64}\mathrm{Zn}$ and
shown with axis breaks between spectral regions. Measured fluorescence signals and their fitted line shapes are displayed in the upper panel; the lower panel shows the fit residuals. For visibility, the $^{67}$Zn and $^{70}$Zn signals are scaled by a factor of six.}
\label{fig:468_identified_transitions}
\end{figure}

\subsubsection{Bosonic isotopes}

For the bosonic isotopes, the ${}^{3}\mathrm{P}_0\rightarrow{}^{3}\mathrm{S}_1$ transition connects the $m_J=0$ sublevels under $\pi$-polarized excitation, resulting in a single resonance unaffected by first-order Zeeman shifts. The isotope-resolved spectra and their shifts relative to $^{64}$Zn are shown in Fig.~\ref{fig:468_identified_transitions} and 
Table~\ref{tab:isotope_shifts_468}, respectively. 

\begin{table}[h]
\caption{Isotope shifts of ${}^{3}\mathrm{P}_0\rightarrow{}^{3}\mathrm{S}_1$
at $468\,\mathrm{nm}$ relative to $^{64}$Zn, compared with
the results of Campbell \textit{et al.}~\cite{Campbell1997}.
All values are given in MHz. Parentheses denote standard
uncertainties. Literature uncertainties are propagated
assuming independent isotope-pair uncertainties.
$^{\dagger}$ denotes the $^{67}$Zn hyperfine centroid.}
\label{tab:isotope_shifts_468}
\begin{ruledtabular}
\begin{tabular}{cD{.}{.}{3.5}c}
Isotope & \multicolumn{1}{c}{This work} & \multicolumn{1}{c}{Ref.~\cite{Campbell1997}} \\
\hline
$^{66}$Zn            & 63.0(11) & 69(5) \\
$^{67}$Zn\rlap{$^{\dagger}$} & 70.3(12) & 75(7) \\
$^{68}$Zn            & 116.2(11) & 117(7) \\
$^{70}$Zn            & 174.9(28) & 183(9) \\
\end{tabular}
\end{ruledtabular}
\end{table}

The measured isotope shifts agree within the combined uncertainties with the earlier results of Campbell \textit{et al.}~\cite{Campbell1997}.

\subsubsection{Hyperfine spectroscopy of $^{67}$Zn}

For $^{67}$Zn, the ${}^{3}\mathrm{P}_0$ state has a single hyperfine level, $F=5/2$, with $\epsilon({}^{3}\mathrm{P}_0,5/2)=0$. The three transitions to ${}^{3}\mathrm{S}_1$ are measured after preparation through ${}^{3}\mathrm{P}_1(F=7/2)\rightarrow{}^{3}\mathrm{S}_1(F'=7/2)$. With $\tilde\nu_{468,F'}\equiv\nu_{468,5/2\rightarrow F'}$, the corresponding degeneracy-weighted centroid is:
\begin{equation}
\bar\nu_{468,67}=\tfrac{1}{18}(4\tilde\nu_{468,3/2}+6\tilde\nu_{468,5/2}+8\tilde\nu_{468,7/2}).
\label{eq:468_hyperfine_centroid}
\end{equation}
The measured components and the centroid obtained using the joint fit of Sec.~\ref{subsec:upper_hfs} are listed in Table~\ref{tab:468_hyperfine_frequencies}.

% TABLE STYLE: same column structure as the 472- and 481-nm hyperfine tables.
\begin{table}[h]
\caption{Measured $^{67}$Zn hyperfine transition frequencies of
${}^{3}\mathrm{P}_0\rightarrow{}^{3}\mathrm{S}_1$ at $468\,\mathrm{nm}$.
Frequencies include AOM and drift corrections; parentheses denote standard uncertainties.}
\label{tab:468_hyperfine_frequencies}
\begin{ruledtabular}
\begin{tabular}{cD{.}{.}{3.11}}
$F\rightarrow F'$ & \multicolumn{1}{c}{Frequency (THz)} \\
\hline
$5/2\rightarrow 3/2$ & 640.3799992(35) \\
$5/2\rightarrow 5/2$ & 640.3831701(35) \\
$5/2\rightarrow 7/2$ & 640.3876079(35) \\
\hline
Hyperfine centroid & 640.3844377(35) \\
\end{tabular}
\end{ruledtabular}
\end{table}

% FLOAT GROUP: finish the preceding spectroscopy topic before starting the next.
% float barrier removed to permit compact journal layout
\subsection{\label{subsec:481trans}Spectroscopy of the
${}^{3}\mathrm{P}_{2}\rightarrow{}^{3}\mathrm{S}_{1}$ transition}

Spectroscopy of the ${}^{3}\mathrm{P}_2$ state follows the readout scheme of Sec.~\ref{subsec:shelving_scheme}. Here, excitation at $481\,\mathrm{nm}$ is detected through the ${}^{3}\mathrm{S}_1\rightarrow{}^{3}\mathrm{P}_1$ decay at $472\,\mathrm{nm}$, allowing spectral rejection of scattered readout light. Modulation and lock-in detection further suppress fluorescence generated in the preparation region.

\subsubsection{Bosonic isotopes}

For the bosonic isotopes, the ${}^{3}\mathrm{P}_2$ state contains
five magnetic sublevels, which can all be populated
through spontaneous decay from ${}^{3}\mathrm{S}_1$.
Under $\pi$-polarized excitation, three $\Delta m_J=0$ components connect $m_J=0,\pm1$ to ${}^{3}\mathrm{S}_1$. At the applied magnetic field, the Zeeman splitting is small compared with the natural linewidth of the ${}^{3}\mathrm{S}_1$ state, so individual components cannot be resolved. The tabulated resonances therefore represent fitted composite line centers.

\begin{figure}[h]
\centering
% SIMON TODO (figure source): distinguish the overlapping residuals of the nearby hyperfine lines with different marker shapes/contrast.
\includegraphics[width=\linewidth]{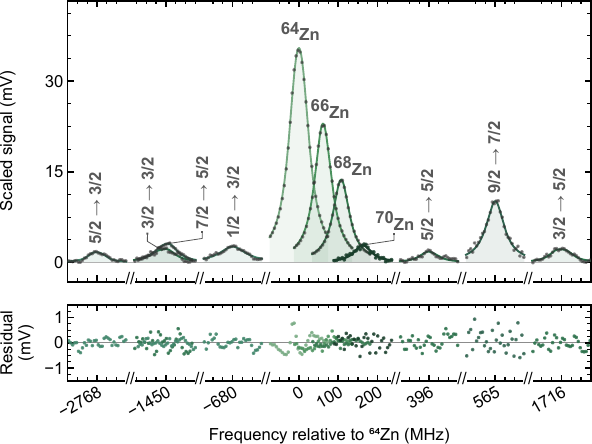}
% CAPTION REVISED: the attached 481-nm PDF contains one spectrum and residuals.
\caption{Isotope-resolved spectra of the ${}^{3}\mathrm{P}_2\rightarrow{}^{3}\mathrm{S}_1$
transition near $481\,\mathrm{nm}$, including resolved $^{67}\mathrm{Zn}$
hyperfine features. The frequency axis is referenced to $^{64}\mathrm{Zn}$;
breaks separate spectral regions. The upper panel shows measured fluorescence
signals and fitted line shapes, while the lower panel shows the residuals. The weak $^{67}$Zn and $^{70}$Zn traces are magnified by a factor of six; the $^{67}$Zn $5/2\rightarrow7/2$ and $7/2\rightarrow7/2$ components are not included in the fitted line set.}
\label{fig:481_identified_transitions}
\end{figure}

The isotope-resolved spectra are shown in
Figure~\ref{fig:481_identified_transitions}.
The corresponding isotope shifts relative to
$^{64}$Zn are summarized in
Table~\ref{tab:isotope_shifts_481}.

\begin{table}[h]
\caption{Isotope shifts of ${}^{3}\mathrm{P}_2\rightarrow{}^{3}\mathrm{S}_1$
at $481\,\mathrm{nm}$ relative to $^{64}$Zn, compared with measurements
from COLLAPS~\cite{Xie2019} and CRIS~\cite{Smets2024} at CERN's ISOLDE
facility. All values are given in MHz. Parentheses denote standard
uncertainties. $^{\dagger}$ denotes the $^{67}$Zn hyperfine centroid.}
\label{tab:isotope_shifts_481}
\begin{ruledtabular}
\begin{tabular}{cD{.}{.}{3.5}cD{.}{.}{3.5}}
Isotope & \multicolumn{1}{c}{This work} & COLLAPS~\cite{Xie2019}
        & \multicolumn{1}{c}{CRIS~\cite{Smets2024}} \\
\hline
$^{66}$Zn                  & 61.5(12)  & 78(3)   & 56.0(16)  \\
$^{67}$Zn\rlap{$^{\dagger}$} & 65.5(20)  & 100(6)  & \multicolumn{1}{c}{\textemdash} \\
$^{68}$Zn                  & 107.5(12) & 141(7)  & 99.4(11)  \\
$^{70}$Zn                  & 162.3(15) & 210(10) & 152.5(28) \\
\end{tabular}
\end{ruledtabular}
\end{table}

Our $481\,\mathrm{nm}$ isotope shifts are systematically smaller than those reported by Xie \textit{et al.}~\cite{Xie2019} using the collinear laser spectroscopy setup COLLAPS at CERN's ISOLDE facility. At the same facility, Smets~\cite{Smets2024} reported shifts from the separate collinear resonance ionization spectroscopy setup CRIS. With all shifts referenced to $^{64}$Zn, the CRIS values tabulated by Smets for $^{66,68,70}$Zn are closer to ours than the COLLAPS values are. The ion-beam energy enters the mass-dependent Doppler correction, and its uncertainty is included in the COLLAPS error budget~\cite{Xie2019}. Whether beam-energy calibration contributes to the discrepancy with our measurements remains unresolved. In contrast, our $468\,\mathrm{nm}$ and $472\,\mathrm{nm}$ isotope shifts agree with those of Campbell \textit{et al.}~\cite{Campbell1997} and Hately and Littlefield~\cite{Hately1958}, respectively.

\subsubsection{Hyperfine spectroscopy of $^{67}$Zn}

For $^{67}$Zn, the nuclear spin $I=5/2$ gives rise
to five hyperfine levels in ${}^{3}\mathrm{P}_2$, with
$F$ ranging from $1/2$ to $9/2$ in integer steps. These connect to the
three ${}^{3}\mathrm{S}_1$ hyperfine levels through nine
dipole-allowed transitions.

All five ${}^{3}\mathrm{P}_2$ hyperfine levels are accessed using two shelving branches at $472\,\mathrm{nm}$. Excitation on the $7/2\rightarrow7/2$ branch populates the three highest-$F$ levels of ${}^{3}\mathrm{P}_2$ by spontaneous decay. Excitation on the $5/2\rightarrow3/2$ branch provides access to the two lowest-$F$ levels as well.

The ${}^{3}\mathrm{S}_1$ upper-state hyperfine structure allows the transition frequencies to be corrected for the upper-state shifts,
\begin{equation}
\tilde\nu_{481,F}=\nu_{481,F\rightarrow F'}-\epsilon({}^{3}\mathrm{S}_1,F'),
\label{eq:481_lower_level}
\end{equation}
where repeated branches originating from the same lower level can be combined. The corresponding centroid follows from the five ${}^{3}\mathrm{P}_2$ degeneracies,
\begin{equation}
\begin{aligned}
\bar\nu_{481,67}=\frac{1}{30}\bigl(&2\tilde\nu_{481,1/2}+4\tilde\nu_{481,3/2}\\
 &+6\tilde\nu_{481,5/2}+8\tilde\nu_{481,7/2}\\
 &+10\tilde\nu_{481,9/2}\bigr).
\end{aligned}
\label{eq:481_hyperfine_centroid}
\end{equation}

Seven of the nine allowed transitions are resolved with sufficient signal for fitting, as shown in Table~\ref{tab:481_hyperfine_frequencies}. Although all five lower hyperfine levels are represented, the weaker $481\,\mathrm{nm}$ signals constrain the common ${}^{3}\mathrm{S}_1$ hyperfine constants less precisely than the $468\,\mathrm{nm}$ and $472\,\mathrm{nm}$ data. We therefore determine the ${}^{3}\mathrm{P}_2$ hyperfine constants and the $481\,\mathrm{nm}$ centroid through a joint weighted least-squares fit of all resolved hyperfine branches at the three wavelengths, using a common ${}^{3}\mathrm{S}_1$ hyperfine structure. The degeneracy-weighted expression defines the centroid; the tabulated value is obtained from the joint fit rather than a direct average of the measured branches.

% TABLE STYLE: same frequency layout as the 468- and 472-nm hyperfine tables.
\begin{table}[h]
\caption{Measured $^{67}$Zn hyperfine components of ${}^{3}\mathrm{P}_2\rightarrow{}^{3}\mathrm{S}_1$ at $481\,\mathrm{nm}$. Frequencies include AOM and reference-drift corrections. Dashes indicate the $5/2\rightarrow7/2$ transition (outside the scan range) and the $7/2\rightarrow7/2$ transition (only observed in one sweep with insufficient signal for a reliable fit). Parentheses denote standard uncertainties.}
\label{tab:481_hyperfine_frequencies}
\begin{ruledtabular}
\begin{tabular}{cD{.}{.}{3.11}}
$F\rightarrow F'$ & \multicolumn{1}{c}{Frequency (THz)} \\
\hline
$1/2\rightarrow 3/2$ & 623.0254401(40) \\
$3/2\rightarrow 3/2$ & 623.0246637(37) \\
$3/2\rightarrow 5/2$ & 623.0278367(38) \\
$5/2\rightarrow 3/2$ & 623.0233525(36) \\
$5/2\rightarrow 5/2$ & 623.0265168(42) \\
$5/2\rightarrow 7/2$ & \multicolumn{1}{c}{---} \\
$7/2\rightarrow 5/2$ & 623.0246721(36) \\
$7/2\rightarrow 7/2$ & \multicolumn{1}{c}{---} \\
$9/2\rightarrow 7/2$ & 623.0266856(35) \\
\hline
Hyperfine centroid & 623.0261860(35) \\
\end{tabular}
\end{ruledtabular}
\end{table}

% LAYOUT: allow the hyperfine constants subsection to follow the 481-nm tables
% without a forced column flush.
\subsection{\label{subsec:upper_hfs}Hyperfine structure of the
$^{67}\mathrm{Zn}$ triplet manifold}

The hyperfine-resolved spectra constrain the magnetic-dipole ($A$) and electric-quadrupole ($B$) constants of the ${}^{3}\mathrm{S}_1$ and ${}^{3}\mathrm{P}_2$ states. The ${}^{3}\mathrm{P}_1$ hyperfine constants were determined in earlier work~\cite{Waldherr2026} with substantially smaller uncertainties than those attainable here and are therefore held fixed in the analysis. The ${}^{3}\mathrm{P}_0$ state has no first-order hyperfine splitting. We generalize Eq.~\eqref{eq:fermionic_hyperfine_model} to all three transitions, with the model frequency
\begin{equation}
\nu_{\lambda,F\rightarrow F'}=\bar\nu_{\lambda,67}+\epsilon({}^{3}\mathrm{S}_1,F')-\epsilon({}^{3}\mathrm{P}_J,F),
\end{equation}
where $J=0,1,2$ for $\lambda=468,472,481\,\mathrm{nm}$, 
respectively. All 17 resolved and assigned hyperfine branches 
are fitted simultaneously by weighted least squares, with 
weights $w_i=1/u_{i,\mathrm{rel}}^2$. The relative uncertainties 
are estimated by removing the common absolute WLM contribution 
in quadrature from the individual frequency uncertainties and 
imposing a lower bound of $1/\sqrt{2}\,\mathrm{MHz}$, consistent 
with the assigned uncertainty of $1\,\mathrm{MHz}$ for a frequency 
difference under the assumption of independent contributions. 
Common calibration and alignment offsets at each wavelength 
are absorbed by the respective centroid parameters and 
accounted for separately in the absolute frequency uncertainties.

The fit comprises seven free parameters: the hyperfine constants 
of the ${}^{3}\mathrm{S}_1$ and ${}^{3}\mathrm{P}_2$ states and 
the three transition centroid frequencies. The fit yields $\chi^2/n_\mathrm{dof}=2.85$ with 
$n_\mathrm{dof}=10$. The excess scatter is accounted for 
by scaling the fit covariance matrix by the reduced $\chi^2/n_\mathrm{dof}$.
Table~\ref{tab:triplet_hyperfine_constants} compares the 
results of the joint and wavelength-specific fits with 
previous measurements.
% SIMON 82,84,85,89,90: check fit weights/covariance and assignments against original analysis; values retained.

% CONSOLIDATED: previously separate 3P2 and 3S1 A/B tables are combined here.
\begin{table}[!tb]
\caption{Hyperfine constants $A$ and $B$ (MHz) of the $^{67}$Zn
triplet manifold. Parentheses denote standard uncertainties.}
\label{tab:triplet_hyperfine_constants}
\begin{ruledtabular}
\begin{tabular}{ccD{.}{.}{4.7}D{.}{.}{3.8}}
State & Measurement & \multicolumn{1}{c}{$A$} & \multicolumn{1}{c}{$B$} \\
\hline
$^{3}\mathrm{P}_1$ & Ref.~\cite{Waldherr2026} & 608.922(3) & -18.995(10) \\
\hline
$^{3}\mathrm{P}_2$ & This work & 531.90(19) & 41.8(25) \\
 & Lurio~\cite{Lurio1962} & 531.987(5) & 35.806(5) \\
 & Yang \textit{et al.}~\cite{Yang2016} & 531.2(11) & 40.9(72) \\
\hline
$^{3}\mathrm{S}_1$ & $472\,\mathrm{nm}$ & 1267.87(16) & -0.28(61) \\
 & $468\,\mathrm{nm}$ & 1268.08(17) & -0.46(66) \\
 & $481\,\mathrm{nm}$ & 1266.1(36) & -4.4(51) \\
 & Joint fit & 1267.94(16) & -0.61(57) \\
 & Wraith \textit{et al.}~\cite{Wraith2017} & 1266.5(18) & \multicolumn{1}{c}{$\approx0$} \\
\end{tabular}
\end{ruledtabular}
\end{table}

The $^{3}\mathrm{P}_2$ dipole constant agrees with earlier atomic-beam and collinear-laser measurements. The quadrupole constant agrees with the collinear result, but differs from the more precise atomic-beam value by approximately 2.4 combined standard uncertainties. 
The independently determined $^{3}\mathrm{S}_1$ constants 
agree within their respective uncertainties. The larger 
uncertainties obtained from the $481\,\mathrm{nm}$ spectra 
arise from the lower signal-to-noise ratio and the 
simultaneous determination of the upper- and lower-state 
hyperfine structures. In particular, the two unresolved 
transitions both terminate in the $F'=7/2$ level, whose 
energy is consequently constrained by only a single 
measured transition. This limits the independent 
determination of the $^{3}\mathrm{S}_1$ hyperfine splittings and 
increases correlations between the fitted hyperfine 
constants. The joint fit overcomes this limitation by 
constraining the common upper-state hyperfine structure 
through the more precise $468$- and $472\,\mathrm{nm}$ 
measurements. The resulting quadrupole constant of the 
$^{3}\mathrm{S}_1$ state remains compatible with zero.

% FLOAT GROUP: finish the preceding spectroscopy topic before starting the next.
% LAYOUT: The cross-section reconstruction table may float to the next
% available two-column page top; do not force a page/column break here.
% The table is placed before the heading in the source so REVTeX
% can place it at the top of the corresponding results page.
\begin{table*}[t]
\caption{Measured optical frequencies and reconstructed
${}^{1}\mathrm{S}_0\rightarrow{}^{3}\mathrm{P}_0$ ($\nu_{310}$) and
${}^{1}\mathrm{S}_0\rightarrow{}^{3}\mathrm{P}_2$ ($\nu_{304}$) frequencies, all in THz. \mbox{$^{\dagger}$ denotes} a hyperfine-centroid reconstruction.}
\label{tab:triplet_reconstruction}
\begin{ruledtabular}
\begin{tabular}{cD{.}{.}{3.11}D{.}{.}{3.11}D{.}{.}{3.11}D{.}{.}{3.11}D{.}{.}{3.11}D{.}{.}{3.11}}
Isotope & \multicolumn{1}{c}{$\nu_{308}$} & \multicolumn{1}{c}{$\nu_{472}$} & \multicolumn{1}{c}{$\nu_{468}$} & \multicolumn{1}{c}{$\nu_{481}$} & \multicolumn{1}{c}{$\nu_{310}$} & \multicolumn{1}{c}{$\nu_{304}$} \\
\hline
$^{64}$Zn & 974.3670180(67) & 634.6858618(34) & 640.3843674(35) & 623.0261205(35) & 968.6685124(83) & 986.0267593(83) \\
$^{66}$Zn & 974.3677060(67) & 634.6859224(34) & 640.3844304(35) & 623.0261820(35) & 968.6691980(83) & 986.0274463(83) \\
$^{67}$Zn\rlap{$^{\dagger}$} & 974.3681033(67) & 634.6859313(34) & 640.3844377(35) & 623.0261860(35) & 968.6695968(83) & 986.0278485(83) \\
$^{68}$Zn & 974.3683800(67) & 634.6859724(34) & 640.3844836(35) & 623.0262280(35) & 968.6698688(83) & 986.0281245(83) \\
$^{70}$Zn & 974.3689740(67) & 634.6860345(36) & 640.3845423(42) & 623.0262828(36) & 968.6704662(87) & 986.0287257(84) \\
\end{tabular}
\end{ruledtabular}
\end{table*}

\subsection{\label{subsec:triplet_reconstruction}
Reconstruction of the ground-state transition frequencies}

The combination of measured transitions allows the frequencies from the ${}^{1}\mathrm{S}_0$ ground state to both metastable states to be reconstructed. Combining the measured
optical frequencies through the common ${}^{3}\mathrm{S}_1$
level eliminates the intermediate-state energy, yielding
\begin{align}
\nu_{310,A}
&=\nu_{308,A}+\nu_{472,A}-\nu_{468,A},
\label{eq:clock_reconstruction}\\
\nu_{304,A}
&=\nu_{308,A}+\nu_{472,A}-\nu_{481,A},
\label{eq:p2_reconstruction}
\end{align}
where $\nu_{310,A}$ and $\nu_{304,A}$ denote the reconstructed
${}^{1}\mathrm{S}_0\rightarrow{}^{3}\mathrm{P}_0$ and
${}^{1}\mathrm{S}_0\rightarrow{}^{3}\mathrm{P}_2$ transition frequencies
of isotope $A$, respectively.

For bosonic isotopes, the reconstruction combines the fitted transition centers. For $^{67}$Zn, the reconstruction uses the hyperfine centroids. Sequences of assigned hyperfine branches through the same upper and lower levels provide an internal check of the assignments, but share the WLM calibration and are not statistically independent. The reconstructed frequencies are summarized in Table~\ref{tab:triplet_reconstruction}. For $^{67}$Zn, the covariance between the fitted blue centroids is retained in the absolute reconstruction.

% Separate the absolute reconstruction (E) from the relative-level shifts (F).
% float barrier removed to permit compact journal layout
% Keep the subsection heading with sufficient introductory text.

\subsection{\label{subsec:triplet_level_isotope_shifts}
Isotope shifts of the ground-state transitions}

The shared $^{3}\mathrm{S}_1$ upper level also permits reconstruction of the isotope shifts of the ${}^{1}\mathrm{S}_0\rightarrow{}^{3}\mathrm{P}_J$ transition frequencies. Using the isotope-shift definition in Eq.~\eqref{eq:isotope_difference}, the isotope shifts
of the metastable-state transitions follow from the measured blue-transition shifts
and the measured isotope shifts of the $308\,\mathrm{nm}$ transition of Ref.~\cite{Waldherr2026}:
\begin{align}
\delta\nu_{310,A}&=\delta\nu_{308,A}+\delta\nu_{472,A}
                         -\delta\nu_{468,A},\label{eq:level_isotope_shift_0}\\
\delta\nu_{304,A}&=\delta\nu_{308,A}+\delta\nu_{472,A}
                         -\delta\nu_{481,A}.\label{eq:level_isotope_shift_2}
\end{align}
The reconstructed transition isotope shifts are given in
Table~\ref{tab:triplet_level_isotope_shifts}.

\begin{table}[H]
\caption{Isotope shifts (MHz) of the ${}^{1}\mathrm{S}_0\rightarrow{}^{3}\mathrm{P}_J$ transitions relative to $^{64}$Zn.
The $^{3}\mathrm{P}_1$ values are from Ref.~\cite{Waldherr2026}, and the others follow from Eqs.~\eqref{eq:level_isotope_shift_0} and \eqref{eq:level_isotope_shift_2}. Parentheses denote standard uncertainties; $^{\dagger}$ indicates hyperfine centroids.}
\label{tab:triplet_level_isotope_shifts}
\begin{ruledtabular}
\begin{tabular}{cD{.}{.}{4.6}D{.}{.}{4.6}D{.}{.}{4.6}}
Isotope & \multicolumn{1}{c}{$\delta\nu_{310}$} & \multicolumn{1}{c}{$\delta\nu_{308}$} & \multicolumn{1}{c}{$\delta\nu_{304}$} \\
\hline
$^{66}$Zn & 687.0(15) & 689.411(3) & 688.4(16) \\
$^{67}$Zn\rlap{$^{\dagger}$} & 1085.1(16) & 1085.933(7) & 1089.9(23) \\
$^{68}$Zn & 1356.8(15) & 1362.390(3) & 1365.5(16) \\
$^{70}$Zn & 1956.1(32) & 1958.358(7) & 1968.7(21) \\
\end{tabular}
\end{ruledtabular}
\end{table}

% FLOAT GROUP: keep the derived isotope-shift tables in their subsection.
% float barrier removed to permit compact journal layout
% The frequency-uncertainty assessment is placed last, after the
% absolute and relative triplet-manifold reconstructions (v5 review).
\subsection{\label{subsubsec:frequency_uncertainties}Frequency uncertainties}

We assessed possible systematic frequency shifts by varying the optical power, magnetic field, and detuning of the $308\,\mathrm{nm}$ excitation frequency. As expected for symmetrically excited Zeeman components, no first-order magnetic shift was resolved within the measurement uncertainties. Higher optical power broadened the resonances without measurably shifting their centers. The slow drift of the ULE reference cavity characterized in Ref.~\cite{Waldherr2026} was also examined: after interleaving the scans with reference measurements of the $^{64}$Zn resonance, no drift-correlated displacement of the resonance centers of the blue transitions was resolved.

The perpendicularity of the laser beams to the atomic beam is established independently in both interaction regions using the $308\,\mathrm{nm}$ transition. The narrow Doppler-free resonances serve as frequency references for aligning the beams to the centers of their Doppler-broadened profiles. The aligned UV beam paths are fixed using irises, which serve as references for the alignment of the $468$ and $481\,\mathrm{nm}$ beams. The $472\,\mathrm{nm}$ beam is made parallel to the UV beam using custom alignment targets. For the residual angular misalignment of the UV beams, we adopt the frequency uncertainties established in Ref.~\cite{Waldherr2026}. For the blue beams, we estimate a relative centering uncertainty of $0.1\,\mathrm{mm}$ over a $150\,\mathrm{mm}$ baseline, corresponding to an angular uncertainty $u_\theta=0.67\,\mathrm{mrad}$. Taking this estimate conservatively as a standard uncertainty and assuming comparable thermal velocity distributions, the mean speed scales with isotope mass as $\bar v_A=466\sqrt{64/A}\,\mathrm{m/s}$. The absolute first-order Doppler contribution is $u_{\mathrm D,\lambda,A}=\bar v_Au_\theta/\lambda$, approximately $0.62$--$0.66\,\mathrm{MHz}$ for the blue transitions. For isotope shifts acquired without realignment, the common angular offset is correlated, yielding $u_{\mathrm D,\lambda,A-64}=|\bar v_A-\bar v_{64}|u_\theta/\lambda$, below $0.03\,\mathrm{MHz}$ for all isotopes. These terms are included in the tabulated uncertainties, assuming independent angular offsets at different blue wavelengths. The alignment estimate for the $472\,\mathrm{nm}$ targets is assumed comparable to that for the iris-defined readout paths.

Interleaved measurements of the $^{64}$Zn resonance reduce the effect of slow frequency drifts. The absolute frequency uncertainty of the blue transitions is dominated by the WLM accuracy of $3.3\,\mathrm{MHz}$ (standard uncertainty), and the uncertainty of the reconstructed ground-state transition frequencies is approximately $8\,\mathrm{MHz}$ under the independent-wavelength assumption described in Sec.~\ref{subsec:frequency_reference}. For isotope shifts, common absolute offsets cancel and the assigned $1\,\mathrm{MHz}$ WLM linearity contribution enters in addition to the statistical, residual drift, and differential Doppler uncertainties.

\section{\label{sec:conclusion}Conclusion and outlook}

We have investigated the triplet-state manifold of neutral zinc through isotope-resolved spectroscopy of the ${}^{3}\mathrm{P}_{0,1,2}\rightarrow{}^{3}\mathrm{S}_1$ transitions at $468$, $472$, and $481\,\mathrm{nm}$. Starting from state-selective excitation on the ${}^{1}\mathrm{S}_0\rightarrow{}^{3}\mathrm{P}_1$ transition at $308\,\mathrm{nm}$, optical shelving provides access to both metastable states, ${}^{3}\mathrm{P}_0$ and ${}^{3}\mathrm{P}_2$. Their populations were probed through complementary fluorescence channels, detecting $481\,\mathrm{nm}$ emission following excitation from ${}^{3}\mathrm{P}_0$ and $472\,\mathrm{nm}$ emission following excitation from ${}^{3}\mathrm{P}_2$. We resolved 17 of the 19 allowed hyperfine branches, enabling a joint determination of the magnetic-dipole and electric-quadrupole hyperfine constants of the ${}^{3}\mathrm{S}_1$ and ${}^{3}\mathrm{P}_2$ states. The isotope shifts at $468\,\mathrm{nm}$ and $472\,\mathrm{nm}$ agree with earlier measurements, whereas those at $481\,\mathrm{nm}$ exhibit significant discrepancies with both sets of literature values.

To our knowledge, we present the first isotope-resolved determinations of the ground-state transition frequencies to both metastable states for all five stable zinc isotopes. For $^{67}$Zn, we obtain reconstructed ${}^{1}\mathrm{S}_0\rightarrow{}^{3}\mathrm{P}_0$ and ${}^{1}\mathrm{S}_0\rightarrow{}^{3}\mathrm{P}_2$ transition frequencies of $968.6695968(83)$ and $986.0278485(83)\,\mathrm{THz}$, respectively. The reconstructed frequencies establish isotope-specific targets for direct spectroscopy with a nominal full search interval of approximately $50\,\mathrm{MHz}$ ($\pm3\sigma$), substantially reducing the interval implied by previously available level energies.

In $^{67}$Zn, hyperfine mixing weakly enables single-photon excitation of the clock transition~\cite{Garstang1962}, whereas the bosonic clock transition remains forbidden without external coupling. For $^{64}$Zn, alternative schemes include E1--M1 two-photon excitation near $620\,\mathrm{nm}$~\cite{Alden2014} and magnetic-field-induced coupling through ${}^{3}\mathrm{P}_1$~\cite{Taichenachev2006}. Cooling on the $214$ and $308\,\mathrm{nm}$ transitions and subsequent trapping in an optical lattice would enable precision clock and isotope comparisons~\cite{Roeser2024,Waldherr2026,Miyake2019}. The demonstrated state-selective readout methods also provide a basis for future coherent control involving both metastable triplet states.
\begin{acknowledgments}
We acknowledge funding from Deutsche Forschungsgemeinschaft DFG through grants INST 217/978-1 FUGG and 496941189, as well as through Germany’s Excellence Strategy – Cluster of Excellence Matter and Light for Quantum Computing (ML4Q) EXC2004/2 – 390534769, and from the European Commission through project 101080164 ``UVQuanT''. We thank Fabian Wolf from PTB Braunschweig for providing us with the UV fiber. We thank Simon J\"ager for theoretical support and Bj\"orn-Benny Bauer for experimental support, including after-hours assistance. We thank the entire team of the UVQuanT consortium for inspiring discussions and technical advice. Data underlying the results presented in this paper are not publicly available at this time, but may be obtained from the authors upon reasonable request.
\end{acknowledgments}

%\nocite{*}

\bibliography{apssamp}% Produces the bibliography via BibTeX.

\end{document}